\documentclass[11pt]{article}
\usepackage[margin=1in]{geometry}
\usepackage[T1]{fontenc}
\usepackage[utf8]{inputenc}
\usepackage{textcomp,lmodern,microtype}
\usepackage{amsmath,amssymb}
\usepackage{graphicx,booktabs}
\usepackage[authoryear,round]{natbib}
\usepackage[hidelinks]{hyperref}
\usepackage{caption}
\title{Thermal front sharpness as an indicator of ocean surface vorticity}
\author{Saksham Gakhar\\[2pt]\small Menlo Park, California, USA\\[1pt]\small \texttt{sakshamg@alumni.stanford.edu}}
\date{}
\begin{document}
\maketitle
\begin{abstract}
Submesoscale fronts in the upper ocean drive vertical exchange and concentrate buoyant material such as oil and debris. The most dynamically active of these fronts stand out by their strong vorticity ($\zeta$) at horizontal scales of a few kilometers. Direct observation of frontal vorticity remains difficult, because no satellite directly measures surface currents at these scales and airborne Doppler radars cover only limited areas for brief periods. Thermal imagery, by contrast, is readily acquired from satellites, aircraft, and drones, yet it captures temperature rather than motion. Numerical models associate sharp fronts with strong vorticity, but few observations test this link across many fronts. Here we ask whether the sharpness of a front in a thermal image, defined as the magnitude of the horizontal sea surface temperature (SST) gradient, $|\nabla_h T|$, indicates the vorticity of the underlying flow. We analyze roughly 15,000 front points from 12 flights over the California Current in October 2022 and April 2023, pairing SST from an airborne infrared camera (MOSES) with surface currents from a Doppler radar (DopplerScatt) flown on the same aircraft during NASA's S-MODE campaigns. Vorticity increases with front sharpness on all 12 flights, by an average of $0.17f$ for every additional 0.1~\textdegree C\,km$^{-1}$, where $f$ is the Coriolis parameter. Mean vorticity rises from near zero at the weakest fronts to $0.50f$ at fronts sharper than 0.3~\textdegree C\,km$^{-1}$, where surface currents also converge. It peaks at the front itself and fades more slowly on the cold side than on the warm side. Point-to-point scatter is large, so front sharpness is not a map of vorticity, but it shows which fronts tend to have the strongest cyclonic vorticity. A ship, drone, or aircraft that can visit only a few fronts should therefore go to the sharpest first. The two usable 2021 flights disagreed, however, so salinity data may be needed to determine where this link holds.
\end{abstract}

\section{Introduction}

At horizontal scales of roughly 1--10~km, the upper ocean is crossed by submesoscale fronts: narrow boundaries where waters of differing temperature and salinity meet. While many of these fronts are quiescent, the most active are among the most energetic features in the upper ocean. Along active fronts, surface water subducts into the interior, transporting heat, carbon, and nutrients downward (\citealp{Thomas2008}; \citealp{McWilliams2016}), while buoyant material remains trapped at the surface and accumulates. Satellite and aerial images of the 2010 Deepwater Horizon oil spill showed surface oil accumulating along such fronts (\citealp{Luo2016}; \citealp{Choi2017}; \citealp{DAsaro2020}), and in a subsequent field experiment in the same region, more than half of approximately 200 surface drifters released over a 20 $\times$ 20~km area converged into a 60 $\times$ 60~m patch within a week (\citealp{DAsaro2018}). Distinguishing dynamically active fronts from quiet ones is therefore central both to estimating vertical tracer exchange and to guiding response efforts for oil spills and marine debris.

Dynamically active fronts are marked by strong vertical relative vorticity ($\zeta$), the local spin of the water. It is typically normalized by the Coriolis parameter $f$, which measures planetary rotation, to form the local Rossby number ($Ro=\zeta/f$). Where $Ro\ll1$, Earth's rotation maintains geostrophic balance and vertical velocities remain weak. As $Ro$ approaches $O(1)$, that balance breaks down and vigorous vertical motions can develop (\citealp{Thomas2008}). The sign of the spin is equally important. In the Northern Hemisphere, water squeezed together by horizontal convergence along a front spins up counterclockwise (cyclonic vorticity, $\zeta/f>0$; \citealp{Barkan2019}), and the drifter aggregation noted above occurred in zones of cyclonic vorticity (\citealp{DAsaro2018}). Numerical simulations combine strong vorticity with strain, which measures how strongly the flow stretches fluid elements, to isolate dynamically significant fronts. In one wintertime simulation of the North Atlantic, cyclonic fronts identified by these criteria occupied only about 5\% of the surface area yet accounted for up to 40\% of the downward tracer transport (\citealp{Picard2024}).

Observing vorticity at kilometer scales remains a major challenge. Because vorticity is a spatial derivative of velocity, computing it amplifies measurement noise, and at a front it must be resolved across widths of only a few kilometers. Conventional satellite altimeters detect structures larger than roughly 100~km, the SWOT wide-swath altimeter was designed to capture wavelengths down to 15~km (\citealp{Archer2025}), and proposed spaceborne Doppler radars target vorticity wavelengths of 15--30~km (\citealp{Wineteer2020}). Airborne Doppler radars (\citealp{Rodriguez2018}) and airborne optical systems (\citealp{Lenain2023}) do resolve kilometer-scale vorticity, but each flight covers an area only about 100~km long, whereas submesoscale fronts are ubiquitous and evolve on timescales shorter than a day (\citealp{Torres2024}). Thermal imagery, by contrast, is acquired daily by satellites wherever skies are clear, and infrared cameras are compact enough for uncrewed aerial vehicles. Prior laboratory work has demonstrated that overhead imagery of a free surface can reveal substantial information about the underlying flow (\citealp{Mandel2019}; \citealp{Gakhar2020}). This motivates a practical question: to what extent can the sharpness of a front in a single thermal image indicate its surface vorticity?

Physically, there are compelling reasons to expect a positive relationship. When confluent currents push warm and cold water together, the temperature boundary sharpens while the same squeezing concentrates planetary vorticity, much as a figure skater spins faster by pulling in her arms. Front sharpness and cyclonic vorticity should therefore intensify together through frontogenesis (\citealp{Barkan2019}). Moreover, a sharp temperature jump is often a sharp density jump, which sustains an along-front current via thermal wind balance; the horizontal shear along the edge of that current provides an additional source of cyclonic vorticity (\citealp{Hoskins1972}). Simulations of the California Current place the strongest cyclonic vorticity on the dense side of fronts (\citealp{Capet2008}), a signature corroborated by observations of individual fronts (\citealp{Marmorino2018}; \citealp{Rascle2020}).

Numerical models support this expectation. In idealized simulations of the Antarctic Circumpolar Current, surface buoyancy gradients are generally largest where vorticity is cyclonic and strain is strong (\citealp{Balwada2021}). In simulations of the Texas--Louisiana shelf, where salinity largely sets the density, higher vorticity accompanies larger density gradients, but strong gradients also occur across a wide range of vorticity (\citealp{Hetland2025}). Large-eddy simulations of a single dense filament show that surface convergence drives the sharpening and that vorticity grows to a peak before turbulence arrests it (\citealp{Sullivan2024}). These studies describe density fronts in models, whereas a camera sees only temperature. \citet{Lenain2026} come closest to the question asked here. In surface currents inferred from satellite thermal images of the Gulf Stream, the strongest temperature gradients lie where vorticity is cyclonic and strain is high (their Figure~4c). Those currents, however, are computed from the temperature gradients themselves, by a neural network trained on an ocean circulation model, so they do not provide an independent test. Their analysis also runs in the opposite direction. It gives the average temperature gradient for a given vorticity and strain, whereas we ask what vorticity to expect from the sharpness of a front in a single thermal image. Observations that link the two quantities have mostly covered individual fronts.

Nevertheless, the correspondence between front sharpness and vorticity cannot be taken for granted. A thermal image records scalar structure, not velocity. A front may remain thermally sharp after the converging currents that formed it have relaxed. Furthermore, temperature is an imperfect proxy for density: where salinity offsets temperature (salinity compensation), a prominent thermal front may represent a weak density contrast and drive little motion. Algorithms that infer surface currents from a single thermal image typically assume both that temperature dictates density and that the flow remains in geostrophic balance (\citealp{IsernFontanet2006}). These assumptions are least reliable at sharp, kilometer-scale fronts. Establishing whether front sharpness indicates vorticity therefore requires contemporaneous, collocated observations of both fields.

NASA's Sub-Mesoscale Ocean Dynamics Experiment (S-MODE) provides such a dataset by flying an infrared camera and a Doppler radar on the same aircraft (\citealp{Farrar2025}). Previous studies using S-MODE observations have examined how wind and waves modulate frontal SST gradients (\citealp{Hypolite2026}), how surface winds respond to fine-scale SST variations (\citealp{Li2026}), the day-to-day evolution of submesoscale eddies during October 2022 (\citealp{Torres2024}), the vertical heat flux carried by those eddies (\citealp{Torres2025}), and the transfer of kinetic energy across scales at fronts (\citealp{Bhuyan2026}). Separately, airborne measurements over a single dense filament have probed nonlinear energy transfers across scales (\citealp{Freilich2023}). For the flight of 24 October 2022, \citet{Farrar2025} mapped SST and vorticity side by side and noted that the temperature and velocity structures agreed closely (their Figure~10). To our knowledge, however, the relationship between front sharpness and surface vorticity has not been quantified across an ensemble of fronts.

Here we quantify this relationship across 12 S-MODE flights, comparing front sharpness ($|\nabla_h T|$) from the camera with vertical relative vorticity ($\zeta/f$) from the radar, which measures currents independently of the thermal images, at roughly 15,000 front points. The flights span two campaigns, October 2022 and April 2023, so we can also ask whether the relationship holds in different conditions. Section~2 describes the airborne instrumentation, data processing, and statistical analysis framework. Section~3 presents the relationship between vorticity and front sharpness, the cross-front vorticity structure, assessments of instrumental artifacts and sensitivity to scale, and an out-of-sample evaluation using four flights from 2021. Section~4 discusses the underlying dynamics, practical applications of thermal imagery, and key limitations, and Section~5 concludes.

\section{Data and methods}

\subsection{Airborne instrumentation and data processing}

S-MODE operated roughly 100--300~km west of San Francisco in the California Current (\citealp{Farrar2025}). Sea surface temperature was measured by the MOSES infrared camera (hereafter, the camera), which provides atmospherically corrected SST at 10~m resolution across a $\sim$5~km swath (\citealp{Molemaker2023}). We average these fields onto a 50~m grid. Surface currents were measured by the DopplerScatt Ka-band Doppler radar (hereafter, the radar), which returns eastward and northward velocity components ($u$, $v$) on a 200~m grid (\citealp{Rodriguez2023}). Both sensors sampled the same water nearly simultaneously: the median time offset between camera imagery and the mean radar observation at a given location is 8~min, and 90\% of locations are separated by less than 32~min.

The two campaigns sampled different fronts. In October 2022 the features sampled included a dense, cold filament (\citealp{NASA2022}). In April 2023 sampling focused on a plume of cool, fresh water carried offshore by the larger-scale currents (\citealp{Farrar2025}). At the edge of such a plume salinity opposes temperature, so the cold side of a front is not necessarily its dense side. On 24 April, for example, the field team described an eddy stirring warm, dense water into colder, lighter water (\citealp{NASA2023}).

Seventeen radar flights in October 2022 and April 2023 coincided with days on which thermal imagery was collected; of these, 12 meet our quality criteria. Three excluded flights contained at most two camera scenes acquired during the flight window. The remaining two failed an internal consistency check for radar velocity errors. For each flight, we constructed separate current maps from odd-numbered and even-numbered flight lines, which sample the same water so that their difference isolates radar error. We evaluate this difference using horizontal divergence ($\delta=\partial u/\partial x+\partial v/\partial y$), which measures how rapidly surface water spreads apart or converges and, like vorticity, amplifies velocity errors. The full map averages the odd and even lines, so its uncertainty is roughly half the typical difference between them. We set the limit at $0.4f$. Divergence error ranges from $0.19f$ to $0.36f$ across the 12 retained flights, compared with $0.61f$ and $0.76f$ on the two excluded flights.

Two known instrumental artifacts are corrected prior to analysis. In October 2022, camera temperatures roll off toward the edges of the swath, introducing spurious along-line fronts; we remove the mean cross-swath profile from each flight line, following a similar correction by \citet{Li2026}. Near the ends of each flight line, the radar views the surface mostly from one side and overestimates fine-scale structure; we therefore discard all cells within one scan radius (12.5~km) of the line ends.

Clouds and seams between camera frames are masked via their high-frequency temperature variance. Clear ocean water is spatially uniform over short distances, typically varying by only $\sim$0.01~\textdegree C within a 50~m patch, whereas clouds introduce substantially greater variability (\citealp{Coakley1982}). We mask any 1~km$^2$ region in which more than 15\% of the 50~m patches exhibit temperature variation exceeding 0.05~\textdegree C. Because even a very sharp front occupies only a narrow band crossing 5--10\% of the patches in a square kilometer, this criterion preserves genuine fronts. Frame seams appear as cross-swath lines of elevated noise and are masked similarly. Finally, a 5.6~km strip on 27 April 2023 that reads up to 4~\textdegree C colder than an overlapping flight line, and was likely obscured by fog, is excluded.

\subsection{Definitions of front sharpness and vorticity}

We quantify front sharpness as the magnitude of the horizontal SST gradient, $|\nabla_h T|$ (in \textdegree C\,km$^{-1}$), where horizontal means along the sea surface (east and north). To suppress residual instrument noise, we first smooth each camera line with a Gaussian filter having a full width at half maximum (FWHM) of 1~km; gradients are computed within individual flight lines to avoid calibration offsets between adjacent swaths, and then averaged onto the radar grid.

Front points are defined as local maxima of $|\nabla_h T|$ across the front that exceed 0.05~\textdegree C\,km$^{-1}$, thinned to at most one point per square kilometer to limit spatial clustering along elongated fronts. Across the 12 flights, this yields 15,047 front points. Most points (57\%) are weak ($<$ 0.1~\textdegree C\,km$^{-1}$), which we retain to capture the full transition from background variability to intense fronts. At the sharp end of the distribution, 912 points exceed 0.3~\textdegree C\,km$^{-1}$; across these fronts, SST changes by approximately 0.6~\textdegree C over 2~km, and the gradient is four to five times larger than in the surrounding water 4--5~km away.

Vertical relative vorticity is computed from the radar velocity fields as $\zeta=\partial v/\partial x-\partial u/\partial y$, where $u$ and $v$ are smoothed with a 2~km FWHM Gaussian filter prior to differentiation, and $x$ and $y$ denote eastward and northward distance. We normalize $\zeta$ by the local Coriolis parameter, $f=8.75\times10^{-5}$~s$^{-1}$, so that $\zeta/f$ is the local Rossby number ($Ro$), with positive values indicating counterclockwise (cyclonic) spin. Divergence $\delta$ is computed from the same smoothed currents and normalized in the same way.

\subsection{Statistical analysis framework}

For each flight, we fit an ordinary least-squares straight line of normalized vorticity ($\zeta/f$) against front sharpness ($|\nabla_h T|$) across all front points on that flight. The resulting slope (in units of $f$ per \textdegree C\,km$^{-1}$) quantifies the mean increase in cyclonic vorticity per unit increase in front sharpness.

Our primary estimate is the unweighted mean of the 12 flight slopes, with 95\% confidence intervals computed from Student's $t$ distribution using the inter-flight variance. We treat each flight, rather than each point, as the unit of observation, because neighboring points along a front share the same water and currents. Flights on neighboring days often cover much of the same area, but we observe that the vorticity has mostly changed in between: where two such flights overlap, the correlation between their vorticity maps averages only 0.12. Averaging the flights in five groups of neighboring days gives a similar mean slope, $1.62f$ per \textdegree C\,km$^{-1}$ (95\% CI: 1.07--2.18). All subsequent averages and confidence intervals across flights follow the same convention as our primary estimate.

\section{Results}

\subsection{Relationship between vorticity and front sharpness}

Figure~1 illustrates a representative flight from 24 October 2022, in which a meandering thermal front separates cooler northern water from warmer southern water. Elevated cyclonic vorticity concentrates along the sharpest segments of the front, although the correspondence is imperfect: certain sharp stretches exhibit modest vorticity, and isolated patches of vorticity appear without an obvious thermal signature.

\begin{figure}[!htb]
\centering
\includegraphics[width=0.74\textwidth]{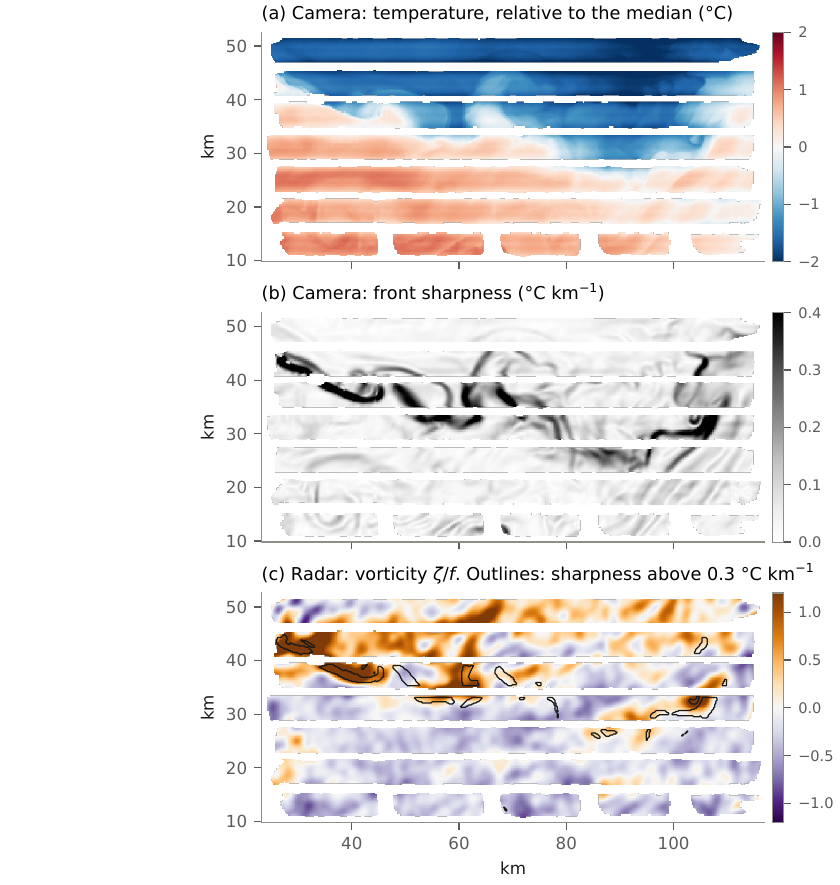}
\caption{Flight of 24 October 2022. (a) Surface temperature relative to the median (\textdegree C) and (b) front sharpness ($|\nabla_h T|$, \textdegree C\,km$^{-1}$) from the MOSES infrared camera. (c) Normalized vertical relative vorticity ($\zeta/f$) from the DopplerScatt radar, positive counterclockwise (cyclonic), shown only where camera data are available. Black outlines enclose fronts sharper than 0.3~\textdegree C\,km$^{-1}$.}
\label{fig:1}
\end{figure}

Across all 12 flights, vorticity increases with front sharpness (Figure~2). Every flight yields a positive slope, ranging from 1.0 to $2.7f$ per \textdegree C\,km$^{-1}$. The 12-flight mean slope is $1.74f$ per \textdegree C\,km$^{-1}$ (95\% CI: 1.36--2.11), corresponding to an increase of roughly $0.17f$ for every additional 0.1~\textdegree C\,km$^{-1}$ in front sharpness. This relationship also holds within each flight: splitting every flight into eastern and western halves yields positive slopes in all 24 subsets, as does splitting into northern and southern halves.

\begin{figure}[!htb]
\centering
\includegraphics[width=1.0\textwidth]{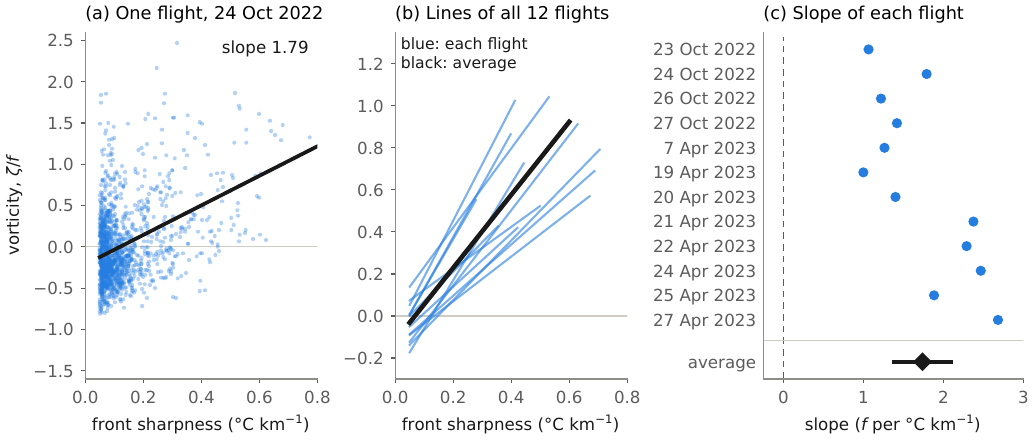}
\caption{(a) Normalized vorticity ($\zeta/f$) against front sharpness ($|\nabla_h T|$) at the front points of the 24 October 2022 flight shown in Figure~1, with the ordinary least-squares fit (a few points lie outside the plotted axes). (b) Fitted lines for all 12 flights (blue), each drawn over the range holding the central 98\% of its points, together with the 12-flight mean (black). (c) Slope of each flight (blue) and the mean slope with its 95\% confidence interval (black); the dashed vertical line at zero indicates no relationship.}
\label{fig:2}
\end{figure}

In binned averages across sharpness classes, mean vorticity increases monotonically from $-0.01f$ at the weakest fronts (0.05--0.1~\textdegree C\,km$^{-1}$) to $0.15f$ (0.1--0.2~\textdegree C\,km$^{-1}$), $0.32f$ (0.2--0.3~\textdegree C\,km$^{-1}$), and $0.50f$ at the sharpest fronts ($>$ 0.3~\textdegree C\,km$^{-1}$; 95\% CI: 0.39--0.60 across the 11 flights containing at least 15 such points). Individual points, however, scatter broadly around these means (Figure~2a): on a typical flight, front sharpness accounts for roughly 8\% of the point-to-point variance in vorticity. At the 912 front points sharper than 0.3~\textdegree C\,km$^{-1}$, the middle 80\% range from $-0.09f$ to $1.20f$, consistent with the wide range of vorticity at strong density gradients in simulations (\citealp{Hetland2025}). Front sharpness therefore indicates the average vorticity of fronts, but not the vorticity at any single location.

The relationship holds in both campaigns, and their average slopes ($1.37f$ per \textdegree C\,km$^{-1}$ in October 2022 and $1.92f$ per \textdegree C\,km$^{-1}$ in April 2023) cannot be distinguished statistically. Vorticity exceeds $0.5f$ at about half of the front points sharper than 0.3~\textdegree C\,km$^{-1}$ in both (46\% and 48\%). In April, however, only 8\% of the front points with such strong vorticity were that sharp, compared with 38\% in October, partly because sharp fronts were rarer. A sharp thermal front therefore means the same in both campaigns, but in April most of the strong vorticity lay elsewhere.

\subsection{Cross-front structure}

If elevated vorticity is dynamically tied to the front itself, it should peak at the frontal axis and decay into the ambient fluid on either side. To test this, we extract cross-front transects oriented perpendicular to each front point (from the cold side to the warm side) and composite temperature and vorticity as a function of cross-front distance (Figure~3).

At the sharpest fronts ($>$ 0.3~\textdegree C\,km$^{-1}$), cyclonic vorticity peaks at the front ($0.50f$) and falls to $0.06f$ within 2~km on the warm side and to $0.07f$ within 5~km on the cold side. Weaker front classes show progressively smaller peaks, and the weakest class (0.05--0.1~\textdegree C\,km$^{-1}$) exhibits no discernible peak at all. Beyond a few kilometers from a sharp front, ambient vorticity is indistinguishable from that near a weak front.

\begin{figure}[!htb]
\centering
\includegraphics[width=1.0\textwidth]{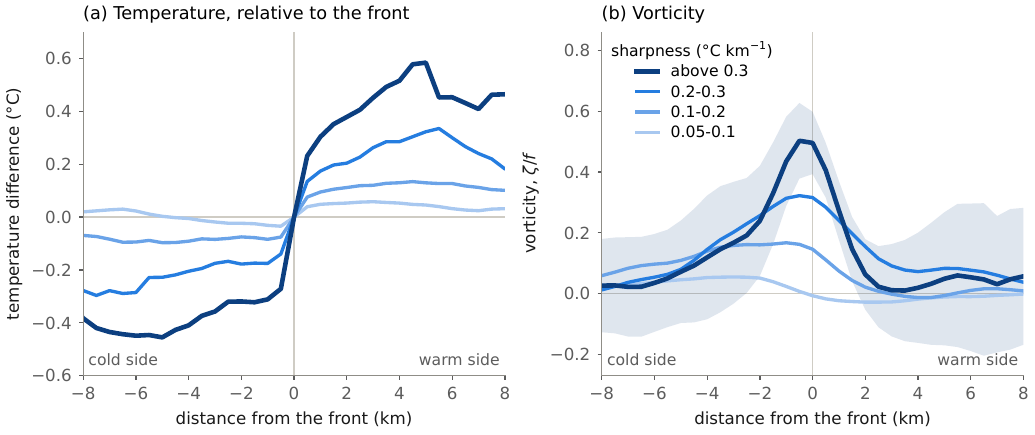}
\caption{Cross-front composites averaged over all 12 flights, oriented perpendicular to the front from the cold side (negative distances) to the warm side, grouped into four classes of front sharpness. (a) Sea surface temperature relative to its value at the front (\textdegree C). (b) Normalized vertical relative vorticity ($\zeta/f$). The shaded band shows the 95\% confidence interval for the sharpest class ($>$ 0.3~\textdegree C\,km$^{-1}$).}
\label{fig:3}
\end{figure}

Vorticity is higher on the cold side of fronts than on the warm side. Averaged 1--4~km from the front, the difference is $0.10f$ (95\% CI: 0.07--0.14), and it is positive on all 12 flights. At the sharpest fronts it is $0.15f$, but less certain (95\% CI: $-0.09$ to 0.39; positive on 8 of the 11 flights with enough such fronts). Simulations place the strongest cyclonic vorticity on the dense side of fronts (\citealp{Capet2008}). We do not evaluate salinity, so we cannot say how often the cold side was also the dense side.

Converging currents could both sharpen a front and spin up its water (Section~4.1), so we also examine divergence. Surface currents do converge at the sharpest fronts. Mean divergence there is $-0.16f$ (95\% CI: $-0.27$ to $-0.04$) and negative on 9 of the 11 flights, compared with $-0.02f$ at the weakest fronts.

\subsection{Assessment of instrumental artifacts}

Because all 12 flights rely on the same pair of sensors, shared systematic errors could potentially induce an artificial correlation. We examine two primary candidates.

First, artifacts aligned with the aircraft track, such as camera swath roll-off along the flight lines, frame seams across them, or residual radar striping, would generate correlations that depend on front orientation. Separating front points into those aligned within 45\textdegree{} of the flight lines and those crossing at larger angles yields mean slopes of 1.76 and $1.59f$ per \textdegree C\,km$^{-1}$, respectively, with positive slopes on all 12 flights in both groups. Track-aligned artifacts are therefore unlikely to explain the observed signal.

Second, because the radar infers surface currents by measuring the motion of short surface waves, imperfect removal of wind-driven wave drift could leave wind signatures inside the current maps. Since surface winds modulate across thermal fronts (\citealp{Li2026}), such residual wind error could mimic frontal vorticity. However, a wind-induced artifact would reverse sign depending on wind direction along the front, producing a cyclonic bias for one orientation and an anticyclonic bias for the opposite. No such reversal appears in our data. At fronts sharper than 0.3~\textdegree C\,km$^{-1}$, mean vorticity is $0.56f$ for one along-front wind orientation (nine flights) and $0.43f$ for the opposite (seven flights). Half of their difference ($\sim$0.06f) indicates the size of a potential wind-induced artifact, which is small relative to the observed $0.50f$ mean.

\subsection{Sensitivity to methodology and scale}

Table~1 evaluates the robustness of the mean slope when individual processing choices are varied one at a time. Across every variation, the slope remains positive on at least 11 of the 12 flights. Alternative quality thresholds yield mean slopes between 1.39 and $1.74f$ per \textdegree C\,km$^{-1}$, placing our baseline estimate at the upper end of that range. Omitting artifact corrections lowers the slope because spurious fronts lack associated vorticity: without the cloud mask, for instance, cloud edges inflate the number of points above 0.3~\textdegree C\,km$^{-1}$ from 912 to 2,240 and pull the mean slope down to $1.11f$ per \textdegree C\,km$^{-1}$.

As expected for a finite-width front, the slope depends on the smoothing scales applied to both fields. Measuring $|\nabla_h T|$ at finer resolution yields larger gradients and thus smaller slopes ($0.87f$ per \textdegree C\,km$^{-1}$ at 400~m FWHM versus $2.13f$ per \textdegree C\,km$^{-1}$ at 2~km FWHM). Our headline value of $0.17f$ per 0.1~\textdegree C\,km$^{-1}$ is therefore specific to 1~km temperature smoothing and 2~km velocity smoothing. The contrast between sharp and weak fronts, however, hardly depends on the temperature scale: the sharpest 5\% of front points carry approximately $0.5f$ more cyclonic vorticity than the weaker half regardless of whether sharpness is evaluated at 400~m ($0.50f$), 1~km ($0.53f$), or 2~km ($0.47f$).

\begin{table}[!htb]
\centering
\caption{Mean slope (with 95\% confidence interval) and number of flights with positive slopes under single-parameter variations of the baseline analysis. The two rows with sharpness smoothed at 400~m and 2~km use only the central half of each camera swath (where cross-swath roll-off is weakest), because the roll-off correction is derived only at 1~km.}
\label{tab:1}
\small
\begin{tabular}{lcc}
\toprule
Analysis & Average slope ($f$ per \textdegree C\,km$^{-1}$) & Positive slopes \\
\midrule
Baseline (Section~2) & 1.74 (1.36--2.11) & 12 of 12 \\
Ends of flight lines retained & 1.72 (1.23--2.20) & 12 of 12 \\
Central half of camera swath only & 1.74 (1.35--2.13) & 12 of 12 \\
Front points $>$ 0.1~\textdegree C\,km$^{-1}$ only & 1.39 (1.06--1.71) & 12 of 12 \\
Two excluded radar flights included & 1.63 (1.27--1.99) & 14 of 14 \\
Cloud mask tolerating 2$\times$ noise & 1.41 (0.94--1.87) & 11 of 12 \\
No cross-swath correction & 1.64 (1.13--2.14) & 12 of 12 \\
No cloud mask & 1.11 (0.51--1.71) & 11 of 12 \\
Sharpness smoothed at 400~m & 0.87 (0.68--1.06) & 12 of 12 \\
Sharpness smoothed at 2~km & 2.13 (1.12--3.13) & 11 of 12 \\
Vorticity smoothed at 3~km & 1.40 (1.04--1.76) & 12 of 12 \\
\bottomrule
\end{tabular}
\end{table}

\subsection{Out-of-sample evaluation (2021 campaign)}

Because the relationship reported above emerged from the 2022--2023 flights, we tested it out of sample using four S-MODE flights from October and November 2021. Prior to downloading those data, we fixed how each slope is computed, an expected mean slope of 0.6--$2.7f$ per \textdegree C\,km$^{-1}$ (the 95\% prediction range implied by the spread among our five groups of neighboring days), and usability thresholds requiring at least three flights, each with radar divergence error $\leq$ $0.4f$ and at least 30 front points above 0.2~\textdegree C\,km$^{-1}$.

Only two flights met these criteria, precluding a definitive test, and their results diverge. The 22 October 2021 flight crossed numerous sharp fronts and reproduces the positive relationship with a slope of $1.04f$ per \textdegree C\,km$^{-1}$. By contrast, the morning flight of 4 November 2021 yields a negative slope of $-0.62f$ per \textdegree C\,km$^{-1}$. Randomly subsampling the 12 main flights to match the weaker sharpness distribution of 4 November (only 31 points above 0.2~\textdegree C\,km$^{-1}$) still produces positive mean slopes, indicating that the lack of sharp fronts alone does not explain the reversal. Neither the camera nor the radar measures salinity, so the cause remains unresolved; plausible physical explanations for the missing relationship include salinity compensation masking the true density front, or a decaying (frontolytic) thermal boundary whose cyclonic vorticity had already dissipated. The remaining two flights failed our pre-specified criteria: 25 October had a radar error of $0.41f$ (slope 0.33), and the afternoon flight of 4 November contained only 13 points above 0.2~\textdegree C\,km$^{-1}$ (slope $-0.70$, also negative).

\section{Discussion}

\subsection{Physical interpretation}

The observed relationship between front sharpness and vorticity should not be interpreted as direct cause and effect; a sharp temperature gradient does not by itself generate spin. The simplest explanation is that both share a common driver. When converging currents push contrasting water masses together, they sharpen the thermal boundary while stretching and concentrating planetary vorticity (\citealp{Barkan2019}). The convergence that we observe at the sharpest fronts (Section~3.2) is consistent with this picture, in which front sharpness is an imprint of recent or ongoing convergence. Sharpness records how much a front has already been squeezed, not how fast it is sharpening now, and in simulations the two do not match exactly (\citealp{Balwada2021}). Vorticity also rises and falls over the life of a front (\citealp{Sullivan2024}), so equally sharp fronts at different stages may carry different vorticity. This may explain part of the scatter.

This explanation by convergence does not require a density front. Converging currents sharpen any temperature contrast they squeeze and spin up the water at the same time, even where salinity offsets the effect of temperature on density. This may be why sharp thermal fronts carried as much vorticity in April 2023, when a cool, fresh plume was sampled, as in October 2022 ($0.48f$ and $0.52f$). However, where salinity cancels the density contrast, a sharp thermal front may carry less vorticity, and we cannot identify such fronts without salinity data.

These measurements add to what models had already established. Simulations link vorticity to density gradients (\citealp{Balwada2021}; \citealp{Hetland2025}; \citealp{Sullivan2024}), and currents inferred from satellite images link it to temperature gradients (\citealp{Lenain2026}). We find the same tendency with currents that a radar measured independently of temperature. Our result can also be used directly: given the sharpness of a front in a thermal image, it tells what vorticity to expect there on average.

\subsection{Practical utility of thermal imagery}

From an observational standpoint, thermal imagery offers a practical way to prioritize fronts by their mean vorticity. At fronts sharper than 0.3~\textdegree C\,km$^{-1}$, 84\% of points exhibit cyclonic vorticity, the sense associated with convergence and surface aggregation, compared with 42\% at the weakest fronts. Of one front point above 0.3~\textdegree C\,km$^{-1}$ and one below 0.1~\textdegree C\,km$^{-1}$ on the same flight, the sharper has the higher vorticity 78\% of the time. For any two front points, that falls to 58\%, barely better than a coin toss. Front sharpness thus separates the extremes well and ranks similar fronts poorly. An observer restricted to sampling only a few fronts in view by ship, drone, or aircraft should therefore target the sharpest thermal boundaries first. The same principle could guide the interpretation of satellite SST snapshots, although its performance at coarser satellite resolutions remains to be tested.

Front sharpness is not, however, a proxy map of vorticity, since the relationship holds only on average and explains a modest fraction of point-to-point variance. Nor does it directly map surface convergence zones where buoyant material accumulates: the sharpest 10\% of the domain contains 15\% of the strongest convergence points (compared with 10\% if they were spread evenly), meaning direct velocity measurements remain necessary to pinpoint exact accumulation sites. Even so, front sharpness in a single image is a simple baseline for more complex inference methods. Sequences of images contain kinematic information unavailable in a single snapshot, as shown in laboratory surface-tracking experiments (\citealp{Gakhar2022}) and recent neural-network retrievals from geostationary SST imagery (\citealp{Lenain2026}). Such methods should outperform this baseline, and the S-MODE flights, which pair thermal images with radar-measured currents, provide a natural benchmark for testing them.

\subsection{Limitations}

These findings derive from a single eastern boundary region sampled primarily during two months, so the reported slope values are tied to the California Current and to our chosen smoothing scales (1~km for SST, 2~km for velocity). Because the radar maps smooth currents to 2~km and composite data acquired over roughly 90~min, while real submesoscale fronts can narrow to 50~m (\citealp{Rascle2020}), peak true vorticities are likely substantially higher than those reported here. In addition, the radar fields are provisional and subject to future reprocessing, and strong cross-front modulations of the surface wave field (\citealp{Vrecica2022}) may introduce subtle wave-induced biases into Doppler current retrievals. We do not evaluate salinity, so we cannot say which fronts were compensated. Other S-MODE platforms, including the ship and gliders, did measure it, and combining their data with these flights would show whether the relationship depends on how strongly salinity offsets temperature. Testing this relationship in other ocean basins, and in high-resolution simulations that resolve temperature, salinity, and velocity simultaneously, would show how broadly it holds.

\section{Conclusion}

Using airborne infrared imagery (MOSES) and Doppler radar current measurements (DopplerScatt) from NASA's S-MODE campaigns, we show that surface vorticity increases with front sharpness in the California Current west of San Francisco. The relationship is positive on all 12 flights in October 2022 and April 2023, averaging $0.17f$ per 0.1~\textdegree C\,km$^{-1}$ (at 1~km temperature and 2~km velocity smoothing). Mean vorticity rises from near zero at the weakest fronts to $0.50f$ at fronts sharper than 0.3~\textdegree C\,km$^{-1}$, where it peaks at the front and fades within a few kilometers, and where surface currents also converge. Only two flights from 2021 were usable, and one shows the relationship while the other does not, so its generality remains to be tested. Even so, a single thermal image can show which submesoscale fronts tend to have the strongest cyclonic vorticity, and so where to sample first.

\section*{Data and code availability}

DopplerScatt and MOSES data are publicly available through NASA PO.DAAC (\citealp{Molemaker2023}; \citealp{Rodriguez2023}). Analysis code and the pre-specified 2021 evaluation protocol are available from the author upon request.

\section*{Acknowledgments}

This work uses data collected by the NASA S-MODE project. I thank the S-MODE science team for making these observations openly available. Claude (Anthropic) was used to assist with the code and text.

\end{document}